\documentclass[11pt,letterpaper]{article}
\usepackage[margin=1in]{geometry}
\usepackage{amsmath,amssymb,amsthm,mathtools}
\usepackage{graphicx,booktabs,array,placeins}
\usepackage[round,authoryear]{natbib}
\usepackage{xurl}
\usepackage{microtype}
\usepackage[hidelinks]{hyperref}
\hypersetup{pdftitle={Transportability and efficient estimation of target pairwise treatment effects},pdfauthor={Lu Mao}}
\newtheorem{theorem}{Theorem}
\newtheorem{proposition}{Proposition}
\newtheorem{lemma}{Lemma}
\theoremstyle{definition}
\newtheorem{assumption}{Assumption}
\newtheorem{condition}{Condition}
\newtheorem{remark}{Remark}
\newenvironment{tabnote}{\par\vskip7pt\footnotesize}{\par}
\providecommand{\pr}{\operatorname{pr}}

\newcommand{\ind}{I}
\newcommand{\norm}[1]{\lVert #1\rVert}

\newcommand{\op}{o_{\mathrm{p}}}
\newcommand{\Op}{O_{\mathrm{p}}}
\newcommand{\trans}{{\mathrm{\scriptscriptstyle T}}}
\newcommand{\bX}{{Z}}

\newcommand{\bx}{{z}}
\newcommand{\bZ}{{\widetilde{Z}}}
\newcommand{\bz}{{\widetilde{z}}}
\newcommand{\bO}{{O}}
\newcommand{\bo}{{o}}
\newcommand{\bW}{{W}}

\newcommand{\full}{\mathrm{full}}

\title{Transportability and efficient estimation of target pairwise treatment effects}
\author{Lu Mao\\[0.35em]
  \small Department of Biostatistics and Medical Informatics\\
  \small University of Wisconsin--Madison\\
  \small 610 Walnut Street, Madison, Wisconsin 53726, U.S.A.\\
  \small \href{mailto:lmao@biostat.wisc.edu}{\texttt{lmao@biostat.wisc.edu}}}
\date{}

\begin{document}
\maketitle

\begin{abstract}
Generalized pairwise comparisons, including the net benefit and win ratio, summarize treatment effects for ordinal, hierarchical, and other complex outcomes. Transporting these effects from a trial sample to a target population requires accounting for population differences in both individuals being compared. Using a randomized source trial and an independent target covariate sample, we establish identification and develop efficient estimation for general target pairwise-comparison estimands. We derive the two-sample efficient influence function and construct an augmented $U$-statistic combining target-pair standardization with weighted source-pair residuals. An exact bias identity establishes double robustness: the estimator is consistent when either the population density ratio or the conditional pairwise mean is consistently estimated. Subject-level cross-fitting accommodates flexible machine learning methods and yields semiparametric efficiency under joint nuisance consistency and a product-rate condition. Pair projections account for overlapping comparisons and uncertainty in both samples. In simulations the augmented estimator had negligible bias when either nuisance model was correct and attained the efficiency bound when both were, while cross-fitted forests and boosting removed the bias of misspecified parametric models. In the third International Stroke Trial, transporting a hierarchical survival--disability comparison from participants outside the United Kingdom to those within it moved the estimated net benefit close to the direct estimate for United Kingdom participants. An accompanying R package implements the methods.
\end{abstract}


\section{Introduction}\label{sec:intro}

Generalized pairwise comparisons evaluate treatment benefit across outcomes with different scales, severities, or clinical priorities. A comparison rule can combine mortality, morbidity, symptoms, and adverse effects without requiring a numerical score for each patient. Hierarchical rules compare higher-priority outcomes first; nonhierarchical rules combine component comparisons without a strict priority order. Win and loss probabilities, net treatment benefit, the win ratio, win odds, and the desirability of outcome ranking probability summarize comparisons between independently drawn treated and control individuals \citep{Finkelstein1999,Buyse2010,Pocock2012,Brunner2021,Evans2015}. The \emph{Handbook of Generalized Pairwise Comparisons: Methods for Patient-Centric Analysis} \citep{Buyse2025} reviews their statistical foundations and clinical uses.

These comparisons have been used in major randomized trials, including ATTR-ACT and ATTRibute-CM for transthyretin amyloid cardiomyopathy \citep{Maurer2018,Gillmore2024}, EMPULSE for acute heart failure \citep{Voors2022}, TRILUMINATE Pivotal for tricuspid regurgitation \citep{Sorajja2023}, and DAPA-MI after myocardial infarction \citep{James2024}. Beyond cardiovascular trials, \citet{Salvaggio2025} reanalysed the CODA trial to compare antibiotics with appendectomy under different outcome priorities. Their growing use raises an external-validity question: how can the estimated pairwise effect be generalized from the trial sample to the target population in which treatment decisions will be made?

Although randomization identifies treatment effects in the population represented by trial participants, these effects may differ in a target population with a different distribution of age, disease severity, or other prognostic characteristics. \emph{Transportability analysis} combines trial data with target-population information under assumptions about which features of the outcome mechanism remain stable \citep{PearlBareinboim2014}. \citet{ColeStuart2010} use covariate weighting to standardize trial results, and \citet{DegtiarRose2023} review the broader literature on transported average effects. Identification also depends on the sampling design \citep{Dahabreh2019,Dahabreh2020}. Here, we consider a randomized source trial with observed outcomes and an independent sample containing target covariates only.

In a single-study setting, a pairwise treatment effect is defined as the expected comparison between two independently drawn individuals from the study population, one under treatment and the other under control. Taking the outcome difference as the kernel, or comparison rule, reduces this estimand to the familiar average treatment effect, whereas nonlinear rules can describe superiority probabilities and compare multivariate outcomes. \citet{Mao2018} studied semiparametric estimation of this general class of effects using causal $U$-statistics and developed locally efficient, doubly robust estimators within a single study population. \citet{Zhang2019} developed doubly robust, locally efficient estimators of Mann--Whitney-type causal effects, and \citet{ChenLi2026} developed $U$-statistic methods for pairwise effects under principal stratification. 

For the average treatment effect, a substantial literature has established methods for transporting trial results to a target population. Under suitable transportability assumptions, the target effect can be identified by averaging conditional outcome differences over the target covariate distribution or by weighting trial participants to represent that distribution. Augmented estimators combine these approaches to achieve double robustness and semiparametric efficiency. In particular, \citet{Rudolph2017} developed targeted estimators for transported treatment effects, and \citet{Lee2023} proposed doubly robust augmented calibration weighting. More general semiparametric data-fusion theory provides tools for deriving efficiency bounds and constructing efficient estimators when information is combined across data sources \citep{LiLuedtke2023}. For a pairwise functional, \citet{Li2023AUC} studied the transport of the area under the receiver operating characteristic curve to a target population under covariate shift.

Although the average treatment effect is a special case, transporting general pairwise effects presents additional challenges. First, the conditional mean difference suffices to identify the transported average treatment effect, but a nonlinear comparison generally depends on features of the outcome distributions beyond their conditional means. Moreover, population differences affect both individuals under comparison, requiring adjustment over pairs of covariate values. At each covariate pair, the comparison depends jointly on the two conditional outcome distributions. A first-order augmentation of separately transported distributions can therefore leave a product of outcome-model errors, so double robustness does not follow as directly as for existing average-effect methods. Finally, overlapping pairs induce dependence, and estimation of the target covariate distribution contributes uncertainty through both members of each pair. These features require identification, augmentation, and inference that explicitly account for the pairwise structure. 

The closest existing construction is the doubly robust area-under-the-curve estimator of \citet{Li2023AUC}, which also combines standardization over target pairs with weighting over source pairs. Their estimand, however, is the accuracy of a fixed prediction model, whereas our
goal is to compare two treatment arms under a general kernel and requires a transport condition on pairs of covariate profiles. This generality matters in practice because the comparison rule is a clinical choice: hierarchical rules with prespecified priorities, thresholds of clinical relevance, and ranking-based summaries such as the desirability of outcome ranking are all covered, so that the rule can follow the clinical question.

To address these challenges, we develop a framework for transporting pairwise-comparison estimands that explicitly accounts for their pairwise structure. We establish identification through the conditional pairwise mean and standardization over target covariate pairs, accounting for population differences in both individuals under comparison. We also clarify how the required transportability conditions differ from those for the average treatment effect. We then derive the source and target components of the canonical gradient and use them to construct an augmented $U$-statistic combining target-pair standardization with weighted source-pair residuals. An exact bias representation establishes double robustness with respect to the population density ratio and the conditional pairwise mean, avoiding the additional outcome-model error product that can remain under a first-order augmentation of separately transported distributions. Subject-level cross-fitting \citep{Chernozhukov2018,ChenLei2025} separates nuisance fitting from evaluation, allowing flexible machine learning methods under joint nuisance consistency and a product-rate condition that ensure semiparametric efficiency. Pair projections account for overlapping comparisons and uncertainty in both samples, providing robust variance estimators. 

Simulations evaluate robustness, efficiency, and interval coverage, and we illustrate the methods by transporting a hierarchical comparison of survival and disability in the third International Stroke Trial. An accompanying R package \texttt{pairtransport} implements the proposed methods and will be made publicly available. To our knowledge, this is the first treatment of transportability for general pairwise-comparison estimands that addresses identification, efficiency, and robust inference together.
\section{Estimand and identification}\label{sec:identification}
\subsection{Data structure and notation}

We distinguish a source population, in which a randomized trial is conducted, from a target population, to which its results are to be transported. For a generic source individual, let $\bX\in\mathcal Z$ denote baseline covariates, $A\in\{0,1\}$ treatment, and $Y\in\mathcal Y$ the observed outcome, and write $\bO=(\bX,A,Y)$. Let $\bZ\in\mathcal Z$ denote the same baseline covariates for a generic target individual. The spaces $\mathcal Z$ and $\mathcal Y$ are standard Borel spaces; $\mathcal Y$ may contain multivariate outcomes. In either population, $Y^a$ denotes the potential outcome under treatment $a$, for $a=0,1$. The same covariate definitions, treatment versions, outcome definitions, and comparison rule are used in both populations.

Let $P$ denote the joint law of $\bO$ and $F=P_\bX$ its derived marginal covariate law. For $a=0,1$ and a measurable outcome set $B\subseteq\mathcal Y$, define
\[
e_a(\bx)=\pr_P(A=a\mid\bX=\bx),\qquad
Q_a(B\mid\bx)=\pr_P(Y\in B\mid\bX=\bx,A=a).
\]
Here, $e_a$ is the treatment probability and $Q_a$ the conditional outcome law in arm $a$. For each $a=0,1$, the source law factors as $P(\mathrm{d}\bx,\{a\},\mathrm{d}y)
=F(\mathrm{d}\bx)e_a(\bx)Q_a(\mathrm{d}y\mid\bx)$.
Let $G$ denote the law of the target covariate vector $\bZ$, and let $\pr_T$ denote probability under the target population law. The conditional and marginal laws of the target potential outcome $Y^a$ are, respectively,
\[
Q_{a,T}(B\mid\bz)=\pr_T(Y^a\in B\mid\bZ=\bz),\qquad
\nu_{a,T}(B)=\int Q_{a,T}(B\mid\bz)G(\mathrm{d}\bz).
\]

The observed data consist of two independent samples: independent and identically distributed source observations $\bO_i=(\bX_i,A_i,Y_i)$ $(i=1,\ldots,n)$ from $P$ and target covariates $\bZ_j$ $(j=1,\ldots,m)$ from $G$, where $n$ and $m$ are the source and target sample sizes, respectively. Only covariates are observed in the target sample, so the observed-data laws are $P$ and $G$, whereas the causal laws $Q_{a,T}$ and $\nu_{a,T}$ determine the target effects to be identified from $(P,G)$.

\subsection{Target estimand: marginal pairwise effect}

For a prespecified measurable comparison kernel $h:\mathcal Y^2\to\mathbb R$, define
\begin{equation}
\theta_h=\iint h(y_1,y_0)\nu_{1,T}(\mathrm{d}y_1)\nu_{0,T}(\mathrm{d}y_0).
\label{eq:estimand}
\end{equation}
The kernel $h(y_1,y_0)$ quantifies the favourability of outcome $y_1$ relative to $y_0$ according to a chosen clinical comparison rule. The corresponding $\theta_h$ summarizes the comparison between two independently drawn target individuals, one under treatment and the other under control. This estimand has the same form as the pairwise causal estimands considered by \citet{Mao2018}, with the potential-outcome distributions now referring to a separate target population.

The choice of $h$ determines the comparison rule. For scalar outcomes, $h(y_1,y_0)=y_1-y_0$ gives the target average treatment effect, $E_T(Y^1)-E_T(Y^0)$, where $E_T$ denotes expectation in the target population. For more general outcomes, let $y_1\succ y_0$ indicate that $y_1$ is clinically preferred to $y_0$ under a prespecified asymmetric preference relation. This relation may reflect a hierarchy of outcome components or a nonhierarchical comparison rule. The indicator functions
$h_W(y_1,y_0)=\ind(y_1\succ y_0)$ and $h_L(y_1,y_0)=\ind(y_0\succ y_1)$
give the target win and loss probabilities $p_W=\theta_{h_W}$ and $p_L=\theta_{h_L}$. Comparisons in which neither outcome is preferred are classified as ties, with probability $1-p_W-p_L$.

These probabilities yield the net treatment benefit $p_W-p_L$, the win ratio $p_W/p_L$, and the win odds $(1+p_W-p_L)/(1-p_W+p_L)$. The ratios require positive denominators. The win odds assigns half of each tie to each treatment group \citep{Brunner2021}. When the comparison follows a prespecified desirability of outcome ranking, $2^{-1}(1+p_W-p_L)$ is the corresponding probability \citep{Evans2015}. The net treatment benefit and this probability are themselves expectations of comparison kernels; the win ratio and win odds are smooth functions of such expectations.

To connect the target estimand to the source data, define the conditional pairwise means
\[
\begin{split}
\mu_T(\bx,\bx')&=\iint h(y_1,y_0)Q_{1,T}(\mathrm{d}y_1\mid \bx)Q_{0,T}(\mathrm{d}y_0\mid \bx'),\\
\mu(\bx,\bx')&=\iint h(y_1,y_0)Q_1(\mathrm{d}y_1\mid \bx)Q_0(\mathrm{d}y_0\mid \bx').
\end{split}
\]
These functions describe the expected comparison between independent individuals with covariate values $\bx$ and $\bx'$ in the target and source populations, respectively. Their dependence on $h$ is suppressed. Averaging $\mu_T$ over two independent target covariate draws gives $\theta_h$.  

\subsection{Identification and assumptions}

The following four assumptions connect the target causal effect to the observed data. Consistency, randomized treatment, and population overlap are the same basic requirements used to transport an average treatment effect \citep{Dahabreh2019,Dahabreh2020,Lee2023}. The change lies in the object assumed transportable, namely, the conditional pairwise mean. 

\begin{assumption}[Consistency]\label{ass:consistency}
In the source population, $Y=Y^a$ whenever $A=a$, for $a=0,1$.
\end{assumption}

\begin{assumption}[Randomized treatment]\label{ass:randomization}
In the source population, $Y^a\perp A\mid\bX$ for each $a=0,1$. The treatment probabilities $e_a(\bx)$ are known and strictly positive for $F$-almost every $\bx$.
\end{assumption}

\begin{assumption}[Population overlap]\label{ass:overlap}
The target covariate law is absolutely continuous with respect to the source covariate law, $G\ll F$.
\end{assumption}

Assumptions~\ref{ass:consistency} and \ref{ass:randomization} identify the source conditional potential-outcome law by $Q_a$. Assumption~\ref{ass:overlap} requires that any covariate set with positive target probability must have positive source probability. The density ratio $r=\mathrm{d}G/\mathrm{d}F$ is the nonnegative function satisfying $G(B)=\int_B r(\bx)F(\mathrm{d}\bx)$ for every measurable covariate set $B$. 

Write $G\otimes G$ for the joint law of two independent target covariate draws.
\begin{assumption}[Transport of conditional pairwise means]\label{ass:transport}
For the chosen comparison kernel $h$, $\mu_T(\bx,\bx')=\mu(\bx,\bx')$ for $G\otimes G$-almost every $(\bx,\bx')$.
\end{assumption}

Assumption~\ref{ass:transport} concerns ordered covariate pairs, including pairs with $\bx\ne\bx'$. In the stroke application of Section~\ref{sec:application}, for example, it requires that the expected comparison between a treated patient with a mild stroke and a control patient with a severe stroke be the same in the source and target populations, and similarly for every other pair of covariate profiles. It holds when the conditional outcome law in each arm is common to the two populations, as shown in Proposition~\ref{prop:identification}, which is plausible when the measured covariates include the prognostic factors and effect modifiers whose distributions differ between the populations. The outcome laws may otherwise differ, provided these expected comparisons do not. For the win ratio and win odds, which are functions of several kernel means, we impose Assumption~\ref{ass:transport} separately on each kernel involved, for example on $h_W$ and $h_L$. Section~\ref{sec:ate-transport} compares Assumption~\ref{ass:transport} with the average-effect transport condition of \citet{Lee2023}, and Remark~\ref{rem:symmetric} gives a weaker version that suffices for identification.



\begin{proposition}\label{prop:identification}
Under Assumptions~\ref{ass:consistency}--\ref{ass:transport}, the target estimand in \eqref{eq:estimand} satisfies
\begin{equation}
\theta_h=\theta(P,G):=\iint\mu(\bx,\bx')G(\mathrm{d}\bx)G(\mathrm{d}\bx').
\label{eq:identification}
\end{equation}
A sufficient condition for Assumption~\ref{ass:transport} is $Q_{a,T}(\cdot\mid \bx)=Q_a(\cdot\mid \bx)$ for $G$-almost every $\bx$ and $a=0,1$.
\end{proposition}

The proof of Proposition~\ref{prop:identification} is given in the supplementary material. We henceforth write $\theta=\theta(P,G)$ for the identified functional. 
Agreement of the same-covariate comparisons,
$\mu_T(\bx,\bx)=\mu(\bx,\bx)$, does not in general identify $\theta_h$. 
A counterexample is provided in the supplementary material.

\subsection{Relationship with average-effect transport under the difference kernel}\label{sec:ate-transport}

For the linear kernel $h(y_1,y_0)=y_1-y_0$, the target estimand becomes the target average treatment effect, $\theta_h=E_T(Y^1)-E_T(Y^0)$. 
Let $m_a(\bx)=E(Y\mid\bX=\bx,A=a)$ and $m_{a,T}(\bz)=E_T(Y^a\mid\bZ=\bz)$
denote the source and target conditional means, respectively. For transporting the average treatment effect, \citet{Lee2023} assume that the conditional treatment effects agree across populations, in that, for $G$-almost every $\bx$,
\begin{equation}
m_{1,T}(\bx)-m_{0,T}(\bx)=m_1(\bx)-m_0(\bx).
\label{eq:cate-transport}
\end{equation}
The relationship between this condition and our Assumption~\ref{ass:transport} for this kernel
is explained in the following proposition.

\begin{proposition}[Additive-kernel transport]\label{prop:additive-transport}
Under Assumptions~\ref{ass:consistency}--\ref{ass:overlap}, suppose $m_a$ and $m_{a,T}$ are integrable under $G$ for $a=0,1$. For $h(y_1,y_0)=y_1-y_0$, the following equivalences hold, with equalities understood $G$-almost everywhere.
\begin{enumerate}
\item[(i)] Assumption~\ref{ass:transport} holds if and only if
$m_{a,T}(\bx)=m_a(\bx)+c$ for some common constant $c$.

\item[(ii)] Condition~\eqref{eq:cate-transport} holds if and only if $m_{a,T}(\bx)=m_a(\bx)+c(\bx)$ for a common integrable function $c(\bx)$.
\end{enumerate}
\end{proposition}

Both conditions allow a change in prognosis shared by the two treatment arms. Condition~\eqref{eq:cate-transport} allows this shift to vary with covariates, whereas Assumption~\ref{ass:transport} requires a constant shift, as illustrated in Figure~\ref{fig:additive-transport}. The proof is given in the supplementary material.

\begin{remark}[Role-symmetrized transport]\label{rem:symmetric}
Assumption~\ref{ass:transport} constrains every ordered covariate pair, but identification uses only its role-symmetrized form. Let $\bar\mu(\bx,\bx')=2^{-1}\{\mu(\bx,\bx')+\mu(\bx',\bx)\}$, and define $\bar\mu_T$ analogously from $\mu_T$. Because two independent target draws are exchangeable, \eqref{eq:identification} continues to hold when Assumption~\ref{ass:transport} is replaced by the requirement that $\bar\mu_T(\bx,\bx')=\bar\mu(\bx,\bx')$ for $G\otimes G$-almost every $(\bx,\bx')$.
This condition is also necessary if \eqref{eq:identification} is to hold for every target covariate law with a bounded density $w$ with respect to $G$. Indeed, $\iint\{\bar\mu_T(\bx,\bx')-\bar\mu(\bx,\bx')\}w(\bx)w(\bx')G(\mathrm{d}\bx)G(\mathrm{d}\bx')=0$ for all such $w$ implies, by polarization, that $\bar\mu_T=\bar\mu$, $G\otimes G$-almost everywhere. For $h(y_1,y_0)=y_1-y_0$, $2\{\bar\mu_T(\bx,\bx')-\bar\mu(\bx,\bx')\}=\omega(\bx)+\omega(\bx')$ with $\omega=(m_{1,T}-m_1)-(m_{0,T}-m_0)$, so the role-symmetrized condition is equivalent to \eqref{eq:cate-transport}. It thus extends the condition of \citet{Lee2023} from the difference kernel to general kernels.
\end{remark}

\begin{figure}[!ht]
\centering
\includegraphics[width=\linewidth]{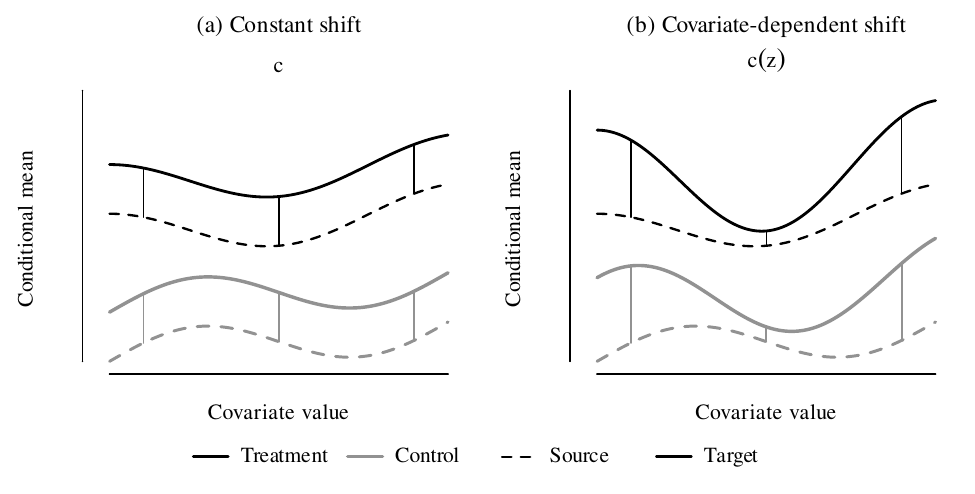}
\caption{Schematic illustration of Proposition~\ref{prop:additive-transport} with a continuous covariate under (a) a constant shift $c$ and (b) a covariate-dependent shift $c(z)$.}

\label{fig:additive-transport}
\end{figure}
\section{Semiparametric inference}\label{sec:efficiency}
\subsection{The source-target canonical gradient components}

The efficient influence function of $\theta(P,G)$ in \eqref{eq:identification} describes uncertainty from each sample and motivates the estimator. We work in a nonparametric observed-data model with unrestricted $F,G,Q_0,Q_1$ and fixed, known treatment probabilities $e_a$. Assumptions~\ref{ass:consistency}--\ref{ass:transport} give the functional its causal interpretation. Write $E_P$ and $E_G$ for expectations under $P$ and $G$, respectively.

\begin{condition}[Boundedness and sample proportions]\label{cond:regularity}
There are finite constants $M,C$ and $\epsilon>0$ such that $|h|\leq M$, $0\leq r\leq C$ $F$-almost surely, and $e_a\geq\epsilon$ $F$-almost surely for $a=0,1$. As $N=n+m\to\infty$, $n/N\to\rho\in(0,1)$.
\end{condition}

These bounds cover win and loss kernels and, as in efficient transport of average effects \citep{Rudolph2017,Lee2023}, ensure finite variance.

Let $\nu_a(B)=\int Q_a(B\mid\bx)G(\mathrm{d}\bx)$ be the source outcome law standardized to target covariates. Under Assumption~\ref{ass:transport} alone, $\nu_a$ need not equal $\nu_{a,T}$. Define
\[
\begin{split}
H_1(y)&=\int h(y,y')\nu_0(\mathrm{d}y'),\qquad
H_0(y)=\int h(y',y)\nu_1(\mathrm{d}y'),\\
b_a(\bx)&=\int H_a(y)Q_a(\mathrm{d}y\mid \bx)\quad(a=0,1).
\end{split}
\]
Here $H_a(y)$ is the comparison score of an arm-$a$ outcome $y$ against an independent outcome from $\nu_{1-a}$, and $b_a(\bX)=E_P\{H_a(Y)\mid\bX,A=a\}$ is its covariate-based prediction within arm $a$; equivalently,
$b_1(\bx)=\int\mu(\bx,\bx')G(\mathrm{d}\bx')$ and
$b_0(\bx)=\int\mu(\bx',\bx)G(\mathrm{d}\bx')$.

\begin{theorem}\label{thm:gradient}
In the observed-data model above, under Assumption~\ref{ass:overlap} and Condition~\ref{cond:regularity}, the efficient influence components for separate source and target averages are
\begin{equation}
\begin{split}
D_S(\bO)&=r(\bX)\left[\frac{A}{e_1(\bX)}\{H_1(Y)-b_1(\bX)\}
+\frac{1-A}{e_0(\bX)}\{H_0(Y)-b_0(\bX)\}\right],\\
D_T(\bZ)&=b_1(\bZ)+b_0(\bZ)-2\theta.
\end{split}
\label{eq:gradient}
\end{equation}
Thus, using an auxiliary sample label $S$, equal to 1 for a source observation and 0 for a target observation, the efficient influence function, or canonical gradient, has the pooled representation
\begin{equation}
D_\rho=\frac{S}{\rho}D_S(\bO)+\frac{1-S}{1-\rho}D_T(\bZ).
\label{eq:canonical}
\end{equation}
Its variance under the pooled law with source fraction $\rho$ gives the efficiency bound at rate $N^{1/2}$:
\begin{equation}
V_\rho=\rho^{-1}E_P(D_S^2)+(1-\rho)^{-1}E_G(D_T^2).
\label{eq:bound}
\end{equation}
\end{theorem}

The source component captures weighted residual variation in the comparison scores, and the target component captures variation in the conditional comparison scores across target covariates. This decomposition extends the single-study efficient influence function $\chi_h$ of \citet[\S2.4]{Mao2018}, where the study and target populations coincide. For source and target samples of sizes $n$ and $m$, respectively,
an efficient estimator has asymptotic variance
$E_P(D_S^2)/n+E_G(D_T^2)/m$. The supplementary material proves Theorem~\ref{thm:gradient}.

For bounded scalar outcomes, the linear kernel $h(y_1,y_0)=y_1-y_0$ reduces \eqref{eq:gradient} to the transported average-effect components considered by \citet{Rudolph2017} and \citet{Lee2023}, with normalization for two independent samples. The supplementary material gives this reduction and compares related sampling designs.
For smooth functions of several pairwise effects, such as the win ratio and win odds, the efficient influence function follows by the chain rule applied to the kernel-specific versions of \eqref{eq:canonical}; the precise result is given in the supplementary material.
\subsection{Estimation and double robustness}\label{sec:estimation}

In \eqref{eq:gradient}, the form of $D_T$ suggests that we can estimate $\theta$ by averaging estimated conditional pairwise means over target covariate pairs, since
$\theta=2^{-1}E_G\{b_1(\bZ)+b_0(\bZ)\}
=E_{G\otimes G}\{\mu(\bZ,\bZ')\}$.
Additionally, the source component $D_S$ suggests that we may improve 
precision and accuracy by augmenting this average with
a weighted residual correction. 

Let $r^\ast:\mathcal Z\to[0,\infty)$ and $\mu^\ast:\mathcal Z^2\to\mathbb R$ be candidate nuisance functions for the density ratio $r$ and conditional
pairwise mean $\mu$, respectively. For $\bo=(\bx,a,y)$ and $\bo'=(\bx',a',y')$, define the weighted residual kernel
\[
K_{r^\ast,\mu^\ast}(\bo,\bo')
=r^\ast(\bx)r^\ast(\bx')\frac{a(1-a')}{e_1(\bx)e_0(\bx')}
\{h(y,y')-\mu^\ast(\bx,\bx')\}.
\]
With fitted functions $\widehat r,\widehat\mu$, the augmented estimator is
\begin{equation}
\widehat\theta_{\full}
=\{m(m-1)\}^{-1}\sum_{j\ne l}\sum
\widehat\mu(\bZ_j,\bZ_l)
+\{n(n-1)\}^{-1}\sum_{i\ne k}\sum
K_{\widehat r,\widehat\mu}(\bO_i,\bO_k),
\label{eq:full-estimator}
\end{equation}
where the first term is the outcome standardization and the second is the weighted residual correction.

At the true, or oracle, nuisance functions, the source residual has mean zero. Moreover, for independent copies $\bO'\sim P$ and $\bZ'\sim G$,
\[
\begin{split}
E\{K_{r,\mu}(\bO,\bO')+K_{r,\mu}(\bO',\bO)\mid\bO\}&=D_S(\bO),\\
E\{\mu(\bZ,\bZ')+\mu(\bZ',\bZ)\mid\bZ\}-2\theta&=D_T(\bZ).
\end{split}
\]
These projections recover the efficient influence components in Theorem~\ref{thm:gradient}.

Estimator \eqref{eq:full-estimator} parallels the doubly robust Mann--Whitney estimator of \citet{Zhang2019} for a single population and the transported area-under-the-curve estimator of \citet{Li2023AUC}, with each source pair residual weighted by $\widehat r(\bX_i)\widehat r(\bX_k)$. Because the target covariate law enters through both pair members, it yields the target component $D_T$ and the exact bias identity below.

To fit $r$, we can first fit a model for the source-membership probability $\pi(\bx)$
to the pooled covariates, for example by logistic regression. With source
fraction $n/(n+m)$, the fitted probabilities give
$\widehat r(\bx)=n\{1-\widehat\pi(\bx)\}/\{m\widehat\pi(\bx)\}$.
A natural way to estimate $\mu$ is to model the conditional outcome
distribution in each source arm and integrate the comparison kernel:
$\widehat\mu(\bx,\bx')=\iint h(y,y')
\widehat Q_1(\mathrm{d}y\mid\bx)
\widehat Q_0(\mathrm{d}y'\mid\bx')$.
An important alternative is provided by the probabilistic index models
of \citet{Thas2012}. For $h(y,y')=\ind(y>y')+2^{-1}\ind(y=y')$,
these models use the observed kernel values as responses and specify
a parametric $\mu(\bx,\bx')$ as their conditional mean.
The supplementary material gives fitting details.

To assess robustness to nuisance misspecification, consider the population
counterpart of \eqref{eq:full-estimator},
$\vartheta(r^\ast,\mu^\ast)=E_{G\otimes G}(\mu^\ast)+E_{P\otimes P}(K_{r^\ast,\mu^\ast})$,
for fixed candidate functions $r^\ast,\mu^\ast$.
The following bias identity and bound determine how errors in these
functions affect consistency.
For a probability law $\Lambda$, write $\norm f_{L^2(\Lambda)}=(\int f^2\,\mathrm{d}\Lambda)^{1/2}$.

\begin{lemma}[Bias identity]\label{lem:bias}
Under Assumption~\ref{ass:overlap} and Condition~\ref{cond:regularity}, for bounded $r^\ast,\mu^\ast$ and the known treatment probabilities $e_a$,
\begin{equation}
\vartheta(r^\ast,\mu^\ast)-\theta
=\iint\{r(\bx)r(\bx')-r^\ast(\bx)r^\ast(\bx')\}
\{\mu^\ast(\bx,\bx')-\mu(\bx,\bx')\}F(\mathrm{d}\bx)F(\mathrm{d}\bx').
\label{eq:bias}
\end{equation}
If $0\leq r,r^\ast\leq C$, the absolute bias is at most
$2C\norm{r^\ast-r}_{L^2(F)}\norm{\mu^\ast-\mu}_{L^2(F\otimes F)}$.
\end{lemma}

The bias identity \eqref{eq:bias} gives consistency when either nuisance
function is consistently estimated, and the oracle projections give the
efficient influence components when both are correct. For smooth models with
a fixed number of parameters, these properties carry over to fitted
estimators under root-$N$ nuisance estimation; the precise conditions are
given in the supplementary material.

\begin{theorem}[Double robustness and local efficiency]\label{thm:dr}
Under Assumption~\ref{ass:overlap},
Condition~\ref{cond:regularity}, and the smooth
working-model and local regularity conditions in the
supplementary material, $\widehat\theta_{\full}$ is
consistent for $\theta$ if either $\widehat r$ or
$\widehat\mu$ consistently estimates its true function
in the corresponding $L^2$ norm.
If both are consistent, $\widehat\theta_{\full}$ is
semiparametrically efficient, attaining the variance bound
\eqref{eq:bound}.
\end{theorem}

The augmented estimator parallels the average-effect transport estimators of
\citet{Dahabreh2020} and \citet{Lee2023}: $r$ adjusts for the covariate
distribution shift, while $\mu$ plays the role of an outcome regression.
The supplementary material proves
Lemma~\ref{lem:bias} and Theorem~\ref{thm:dr}, explains the
connections with average-effect estimation under an additive kernel,
and compares alternative constructions for finite outcome spaces.

Variance estimation combines the subject-level pair projections from both
samples with the influence of the fitted nuisance parameters, which, as in
standard cases \citep{Tsiatis2006, Mao2018}, vanishes when both models are
correct but not necessarily when only one is. The supplementary material gives
a sandwich variance estimator and Wald intervals valid under either correct model.
\subsection{Cross-fitted estimation and inference}\label{sec:crossfit}

Cross-fitting accommodates flexible nuisance estimates by computing each
subject's contribution using nuisance functions fitted on other subjects,
reducing bias from overfitting. For pairwise comparisons, both subjects
must be excluded from fitting.

Partition the source indices $\{1,\ldots,n\}$ into $K$ folds
$I_1,\ldots,I_K$ and the target indices $\{1,\ldots,m\}$ into
$J_1,\ldots,J_K$, using the same number of folds for simplicity.
Here $K\geq2$ is fixed, and fold assignments are independent of the
observations. Within each sample, fold sizes differ by at most one,
with $n_k=|I_k|\geq2$ and $m_k=|J_k|\geq2$.
For fold $k$, fit and tune $\widehat r_k,\widehat\mu_k$ using only
subjects outside $I_k$ and $J_k$, then compute the estimate from pairs
within $I_k$ and $J_k$.

For an index set $B$ from either sample with $|B|\geq2$, let $\bW_i$
denote $\bO_i$ in the source sample or $\bZ_i$ in the target sample.
For a pairwise kernel $f$, write
$\mathbb U_Bf=\{|B|(|B|-1)\}^{-1}\sum_{i\ne l:i,l\in B}\sum
f(\bW_i,\bW_l)$ for its average over ordered pairs of distinct
subjects. The cross-fitted estimator is
\begin{equation}
\widehat\theta=K^{-1}\sum_{k=1}^K\widehat\theta_k,\qquad
\widehat\theta_k=\mathbb U_{J_k}\widehat\mu_k+
\mathbb U_{I_k}K_{\widehat r_k,\widehat\mu_k}.
\label{eq:crossfit}
\end{equation}

Under Assumption~\ref{ass:overlap}, Condition~\ref{cond:regularity}, and the boundedness requirement below,
Lemma~\ref{lem:bias} gives consistency of \eqref{eq:crossfit} if either
nuisance function is consistently estimated in every fold in the
corresponding $L^2$ norm.
For efficient inference, write $\epsilon_{r,k}=\norm{\widehat r_k-r}_{L^2(F)}$
and $\epsilon_{\mu,k}=\norm{\widehat\mu_k-\mu}_{L^2(F\otimes F)}$.

\begin{condition}[Nuisance estimation]\label{cond:rates}
For fixed finite constants $C_1,M_1$, the fitted functions satisfy
$0\leq\widehat r_k\leq C_1$ and $|\widehat\mu_k|\leq M_1$ almost
surely for every fold, and
\[
\max_k(\epsilon_{r,k}+\epsilon_{\mu,k})=\op(1),\qquad
\max_k \epsilon_{r,k}\epsilon_{\mu,k}=\op(N^{-1/2}).
\]
\end{condition}

The root-$N$ nuisance estimation assumed in Section~\ref{sec:estimation}
is unnecessary here: $\epsilon_{r,k},\epsilon_{\mu,k}=\Op(N^{-1/3})$, for example, suffice.
For example, probability forests or boosted trees can estimate the membership
probabilities for $\widehat r_k$, and $\widehat\mu_k$ can integrate $h$ over fitted
outcome laws or predict kernel values from both subjects' covariates, with
tuning by subject-level cross-validation within training samples.

\begin{theorem}\label{thm:crossfit}
In the observed-data model of Section~\ref{sec:efficiency}, under
Assumption~\ref{ass:overlap} and Conditions~\ref{cond:regularity} and \ref{cond:rates},
the cross-fitted estimator in \eqref{eq:crossfit} satisfies
\begin{equation}
\widehat\theta-\theta
=n^{-1}\sum_{i=1}^nD_S(\bO_i)+m^{-1}\sum_{j=1}^mD_T(\bZ_j)
+\op(N^{-1/2}).
\label{eq:linear}
\end{equation}
If $V_\rho>0$, $N^{1/2}(\widehat\theta-\theta)$ converges to $N(0,V_\rho)$.
If these conditions also hold along regular local submodels, the estimator
is regular and attains the efficiency bound \eqref{eq:bound}.
\end{theorem}

This extends the cross-fitting approach of \citet{Chernozhukov2018}
and the average-effect transport results of \citet[Theorem~4]{Lee2023}:
Lemma~\ref{lem:bias} controls the pairwise bias, while the projections
in Section~\ref{sec:estimation} give \eqref{eq:linear}.
The supplementary material proves consistency and Theorem~\ref{thm:crossfit}.
By \eqref{eq:linear}, the variance of $\widehat\theta$ is estimated by the
empirical variances of the estimated source and target influence components,
divided by $n$ and $m$, respectively, as justified in the supplementary material.
Cross-fitting increases computation, but flexible models make joint
consistency, and hence efficient inference, more plausible. The working-model
approach is computationally simpler and also efficient when both models are
correct, but relies on more restrictive specifications.
\section{Simulation studies}\label{sec:simulations}
\subsection{Design}

We consider ordinal and hierarchical outcomes, with net benefit as the target
effect. The source covariate vector is $\bX=(Z_1,Z_2)^{\trans}$, with independent components, $Z_1$ uniform on $(-1,1)$ and
$Z_2$ Bernoulli with success probability $1/2$; treatment is independently assigned
with probability $1/2$. Source and target conditional outcome laws agree, except in the final scenario of Section~\ref{sec:sim-working}.
The first two studies take $n$ and $m$ from $\{400,1600\}$, and
the hierarchical-outcome study uses $n=m\in\{800,1600\}$. Each setting is replicated 2000 times.

As simple alternatives to the augmented estimator in \eqref{eq:full-estimator},
a standardization estimator uses only the first term of \eqref{eq:full-estimator}; a weighting estimator uses its source term with $\widehat\mu=0$.
Cross-fitted augmentation uses $K=5$
folds and the variance estimate described in Section~\ref{sec:crossfit}.

\subsection{Working-model robustness and efficiency}\label{sec:sim-working}

The target density ratio is $r(\bx)\propto\exp(2z_1+0.5z_2)$.
Outcomes have seven ordered categories, with lower categories preferable, so that the net-benefit kernel is
$h(y_1,y_0)=\ind(y_1<y_0)-\ind(y_1>y_0)$.
Each outcome is drawn from the categorical law $q_{a,s}(\bx)=\pr(Y=s\mid\bX=\bx,A=a)$, $(s=0,\ldots,6)$, which mixes a dispersed profile $L_{a,s}(z_2)$ with a profile concentrated at category $d_a(z_2)=2+z_2-a\ind(z_2=0)$:
\[
q_{a,s}(\bx)=(1-t)L_{a,s}(z_2)+t[0.98\ind\{s=d_a(z_2)\}+0.02L_{a,s}(z_2)],\quad t=(z_1+1)/2.
\]
The dispersed profiles $L_{a,s}$ are given in the supplementary material.

The true target net benefit is $\theta = 0.11$. 
The conditional pairwise mean net benefit has the form
$\mu(\bx,\bx')=\phi(\bx)^{\trans}\Gamma\phi(\bx')$,
where $\phi(\bx)=(1,z_1,z_2,z_1z_2)^{\trans}$ and $\Gamma$ is a
coefficient matrix. We estimate $\mu$ by an identity-link probabilistic index model, regressing $h(Y_i,Y_k)$ on this form by least squares over source pairs with $A_i=1$ and $A_k=0$.
We estimate the density ratio $r$ by fitting a pooled logistic regression
for source membership on $(z_1,z_2)$ and converting the fitted probabilities
to density ratios as described in Section~\ref{sec:estimation}.

Both full models are correct. Reduced ratio and probabilistic index models omit all terms in $z_2$ or $z'_2$, and crossing full and reduced specifications gives four scenarios.
Standardization and augmentation use the same estimate of $\mu$.

Table~\ref{tab:sim-robustness} shows the results for $n=m$. Augmentation is nearly unbiased, with coverage close to the nominal level, whenever at least one model is correct, whereas weighting
and standardization are biased once their own model is wrong, in agreement with Theorem~\ref{thm:dr}.
When neither model is correct, all three estimators share a bias that does not shrink with the sample size and
matches the limit given by Lemma~\ref{lem:bias}, so that coverage deteriorates as the samples grow.

When both models are correct, augmentation is the most precise of the three estimators: weighting and standardization
attain about one half and three quarters of its efficiency, respectively. Its standard deviation approaches
that of the oracle and the square root
of the efficiency bound in \eqref{eq:bound} as the samples grow, supporting the
local-efficiency conclusion of Theorem~\ref{thm:dr}. When only the ratio model is correct, augmentation loses this advantage
and performs like weighting. The supplementary material explains the efficiency gain through covariate-dependent variability
in the comparison score and reports unequal sample sizes and other population shifts.
It also reports a scenario in which the target treated-arm outcome law differs from the source law but every conditional pairwise net-benefit mean is unchanged, so that Assumption~\ref{ass:transport} holds without equal outcome laws; the augmented estimator remains nearly unbiased there, with coverage close to the nominal level.
\begin{table}[tbp]
\setlength{\belowcaptionskip}{6pt}
\caption{Double robustness and local efficiency under smooth parametric models for the density ratio and the conditional pairwise mean}
\label{tab:sim-robustness}
\setlength{\tabcolsep}{3.5pt}
\begin{tabular*}{\textwidth}{@{\extracolsep{\fill}}lrrrrrcrrrrr@{}}
\toprule
 & \multicolumn{5}{c}{$n=400$, $m=400$} & & \multicolumn{5}{c}{$n=1600$, $m=1600$}\\
\cmidrule{2-6}\cmidrule{8-12}
Method & Bias & SE & SEE & CP & RE & & Bias & SE & SEE & CP & RE\\
\midrule
\multicolumn{11}{l}{Both models correct}\\
\quad Weighting & $-0.1$ & $7.0$ & $7.0$ & $94.8$ & $55.2$ & & $-0.1$ & $3.5$ & $3.5$ & $95.2$ & $51.2$\\
\quad Standardization & $-0.1$ & $6.0$ & $5.9$ & $94.6$ & $73.5$ & & $0.0$ & $2.9$ & $2.9$ & $94.9$ & $73.8$\\
\quad Augmented & $-0.1$ & $5.2$ & $5.1$ & $95.2$ & $100.0$ & & $0.0$ & $2.5$ & $2.5$ & $94.8$ & $100.0$\\
\quad Oracle augmented & $-0.1$ & $5.0$ & $4.9$ & $95.2$ & $105.7$ & & $0.0$ & $2.5$ & $2.5$ & $94.8$ & $100.5$\\
\quad Efficiency bound & -- & $5.0$ & -- & -- & -- & & -- & $2.5$ & -- & -- & --\\
\addlinespace[5pt]
\multicolumn{11}{l}{Only ratio model correct}\\
\quad Weighting & $-0.1$ & $7.0$ & $7.0$ & $94.8$ & $104.2$ & & $-0.1$ & $3.5$ & $3.5$ & $95.2$ & $101.9$\\
\quad Standardization & $6.5$ & $7.6$ & $7.7$ & $87.3$ & -- & & $6.4$ & $3.9$ & $3.8$ & $60.0$ & --\\
\quad Augmented & $0.0$ & $7.1$ & $7.1$ & $94.7$ & $100.0$ & & $-0.1$ & $3.5$ & $3.5$ & $95.4$ & $100.0$\\
\addlinespace[5pt]
\multicolumn{11}{l}{Only the $\mu$ model correct}\\
\quad Weighting & $6.4$ & $7.5$ & $7.5$ & $86.2$ & -- & & $6.4$ & $3.9$ & $3.8$ & $59.7$ & --\\
\quad Standardization & $-0.1$ & $6.0$ & $5.9$ & $94.6$ & $75.0$ & & $0.0$ & $2.9$ & $2.9$ & $94.9$ & $76.1$\\
\quad Augmented & $-0.1$ & $5.2$ & $5.1$ & $95.0$ & $100.0$ & & $0.0$ & $2.6$ & $2.5$ & $94.6$ & $100.0$\\
\addlinespace[5pt]
\multicolumn{11}{l}{Neither model correct}\\
\quad Weighting & $6.4$ & $7.5$ & $7.5$ & $86.2$ & -- & & $6.4$ & $3.9$ & $3.8$ & $59.7$ & --\\
\quad Standardization & $6.5$ & $7.6$ & $7.7$ & $87.3$ & -- & & $6.4$ & $3.9$ & $3.8$ & $60.0$ & --\\
\quad Augmented & $6.5$ & $7.6$ & $7.5$ & $85.0$ & -- & & $6.4$ & $3.8$ & $3.8$ & $59.7$ & --\\
\bottomrule
\end{tabular*}
\begin{tabnote}
SE, empirical standard deviation; SEE, mean estimated standard error; CP, empirical coverage percentage of the 95\% confidence interval; RE, percentage efficiency relative to the augmented estimator in the same scenario. Bias, SE and SEE are multiplied by $10^2$. Each entry is based on 2000 replicates; the largest Monte Carlo standard error of the bias is $0.17$.
\end{tabnote}
\end{table}

\subsection{Flexible nuisance estimation by cross-fitting}

We compare parametric and flexible, cross-fitted nuisance estimation for the augmented
estimator under nonlinear covariate effects. We retain the seven-category
outcome and net-benefit kernel, but set
$r(\bx)\propto\exp\{0.75(3z_1^2-1)\}$.
The category probabilities
$q_{a,s}(\bx)=\pr(Y=s\mid\bX=\bx,A=a)$ satisfy
$q_{a,s}(\bx)\propto p_s\exp[s\{v(\bx)-a\delta(\bx)\}/6]$
$(s=0,\ldots,6)$, where $v(\bx)=0.6z_1+0.4(z_2-1/2)$ describes
baseline severity and $\delta(\bx)=0.35+0.5(3z_1^2-1)$
is the treatment shift.
The fixed category weights $p_s$ are given in the supplementary material.
The conditional pairwise net benefit is
$\mu(\bx,\bx')=\sum_{s=0}^6\sum_{t=0}^6h(s,t)q_{1,s}(\bx)q_{0,t}(\bx')$,
and the true target net benefit is $\theta=0.12$.

Parametric estimation uses pooled logistic regression for source membership
and separate multinomial logistic regressions for the two treatment arms.
Full models include $(1,z_1,z_2,z_1^2)$ and correctly specify both $r$ and
$\mu$; reduced models omit $z_1^2$, making both nuisance specifications
incorrect. Flexible estimation uses probability forests or boosted trees
with only $(z_1,z_2)$ as inputs. In each approach, fitted membership
probabilities give $\widehat r$, and fitted category probabilities give
$\widehat\mu$ through the sum above. The flexible fits use the five-fold cross-fitting of Section~\ref{sec:crossfit}, with tuning and calibration on training subjects only; details are in the supplementary material.
Correct parametric models and the oracle serve as benchmarks.

As summarized in Table~\ref{tab:sim-flexible}, the reduced parametric models produce a bias that persists as the samples grow,
so that coverage falls well below the nominal level at the larger source sample size. Forests and boosting remove this
bias without specifying the quadratic term, and their coverage stays close to the nominal level, slightly below it for forests,
whose estimated standard errors are somewhat too small. With the larger source sample, both flexible approaches are almost as precise as the correct parametric models
and the oracle. With the smaller source sample they lose some precision, most visibly for forests when the target sample is large.
This flexibility comes at a computational cost, with running times about two orders of magnitude longer than for the
parametric models.
The supplementary material gives further comparisons of the
flexible approaches, examines how errors in
$\widehat r$ and $\widehat\mu$
contribute to bias, and reports direct probabilistic index model fitting, additional
variance comparisons, trial-calibrated simulations and sensitivity analyses under violations of conditional pairwise transportability.

\begin{table}[tbp]
\setlength{\belowcaptionskip}{6pt}
\caption{Augmented estimation with parametric and flexible, cross-fitted nuisance models}
\label{tab:sim-flexible}
\begin{tabular*}{\textwidth}{@{\extracolsep{\fill}}lrrrrcrrrr@{}}
\toprule
 & \multicolumn{4}{c}{$n=400$; bound $7.0$} & & \multicolumn{4}{c}{$n=1600$; bound $3.5$}\\
\cmidrule{2-5}\cmidrule{7-10}
Nuisance estimation & Bias & SE & SEE & CP & & Bias & SE & SEE & CP\\
\midrule
\multicolumn{10}{l}{$m=400$}\\
\quad Parametric, reduced & $-5.8$ & $5.6$ & $5.7$ & $83.5$ & & $-5.8$ & $2.8$ & $2.8$ & $46.9$\\
\quad Parametric, correct & $0.0$ & $7.0$ & $7.1$ & $94.3$ & & $0.0$ & $3.5$ & $3.6$ & $95.1$\\
\quad Flexible, forests & $-0.1$ & $7.8$ & $7.4$ & $93.7$ & & $0.0$ & $3.7$ & $3.4$ & $92.2$\\
\quad Flexible, boosting & $-0.3$ & $7.4$ & $7.3$ & $94.6$ & & $-0.3$ & $3.6$ & $3.6$ & $95.3$\\
\quad Oracle & $0.0$ & $6.9$ & $7.0$ & $95.0$ & & $0.0$ & $3.5$ & $3.5$ & $95.7$\\
\addlinespace[5pt]
\multicolumn{10}{l}{$m=1600$}\\
\quad Parametric, reduced & $-5.7$ & $5.4$ & $5.7$ & $84.2$ & & $-5.7$ & $2.8$ & $2.8$ & $47.2$\\
\quad Parametric, correct & $0.1$ & $7.0$ & $7.0$ & $93.8$ & & $0.0$ & $3.5$ & $3.5$ & $94.8$\\
\quad Flexible, forests & $-0.2$ & $9.5$ & $9.0$ & $93.5$ & & $0.1$ & $3.8$ & $3.5$ & $93.4$\\
\quad Flexible, boosting & $-0.3$ & $7.2$ & $7.1$ & $93.6$ & & $-0.1$ & $3.6$ & $3.6$ & $95.1$\\
\quad Oracle & $0.1$ & $7.0$ & $7.0$ & $95.0$ & & $0.1$ & $3.5$ & $3.5$ & $95.2$\\
\bottomrule
\end{tabular*}
\begin{tabnote}
See note to Table~\ref{tab:sim-robustness}. Bound, square root of the semiparametric efficiency bound, multiplied by $10^2$. The largest Monte Carlo standard error of the bias is $0.21$.
\end{tabnote}
\end{table}

\subsection{Hierarchical outcomes across follow-up horizons}\label{sec:sim-hierarchical}

Next, we assess the proposed methods on hierarchical composite outcomes,
for which generalized pairwise comparison estimands are most commonly used.
We simulate survival, a nonfatal clinical event, and a longitudinal
biomarker over two years, with complete follow-up through two years or
death. Twelve possible outcome histories specify death time, first-event
time, and biomarker slope. While alive, subject $i$ has biomarker
$B_i(t)=B_i(0)+tV_i$, measured every six months, where
$B_i(0)\sim N(0,1)$ has the same distribution in both randomized arms.
Treatment affects the slope distribution, allowing biomarker differences
to develop over time. At each horizon $\tau\in\{0.5,1,1.5,2\}$ years,
survival is compared first: a survivor wins over a death, and later death
is preferable when both subjects die. Among two survivors, event-free subjects win over those
with an event, and later event time is preferable. If this comparison ties, smaller biomarker
change from baseline wins when the difference exceeds $0.5$ units.
Each horizon defines a win--loss kernel $h_\tau$ and a corresponding
target net benefit $\theta(\tau)$.

We compare augmented estimation using working models and flexible,
cross-fitted forests. Working models use pooled logistic regression for
population membership and arm-specific multinomial regressions for
outcome-history probabilities, all with covariates $(z_1,z_2)$.
Flexible estimation replaces these regressions with probability forests
and uses five-fold cross-fitting. Both approaches obtain the conditional
pairwise means by integrating $h_\tau$ against fitted history
probabilities, reusing the nuisance fits across horizons. The linear
setting correctly specifies both working models; the nonlinear setting
includes quadratic covariate effects omitted from these models. In the latter,
the target population places more weight on covariate regions with
greater treatment benefit. The supplementary material gives the generating
laws, fitting details, and full performance tables.

\begin{figure}[tbp]
\centering
\includegraphics[width=\textwidth]{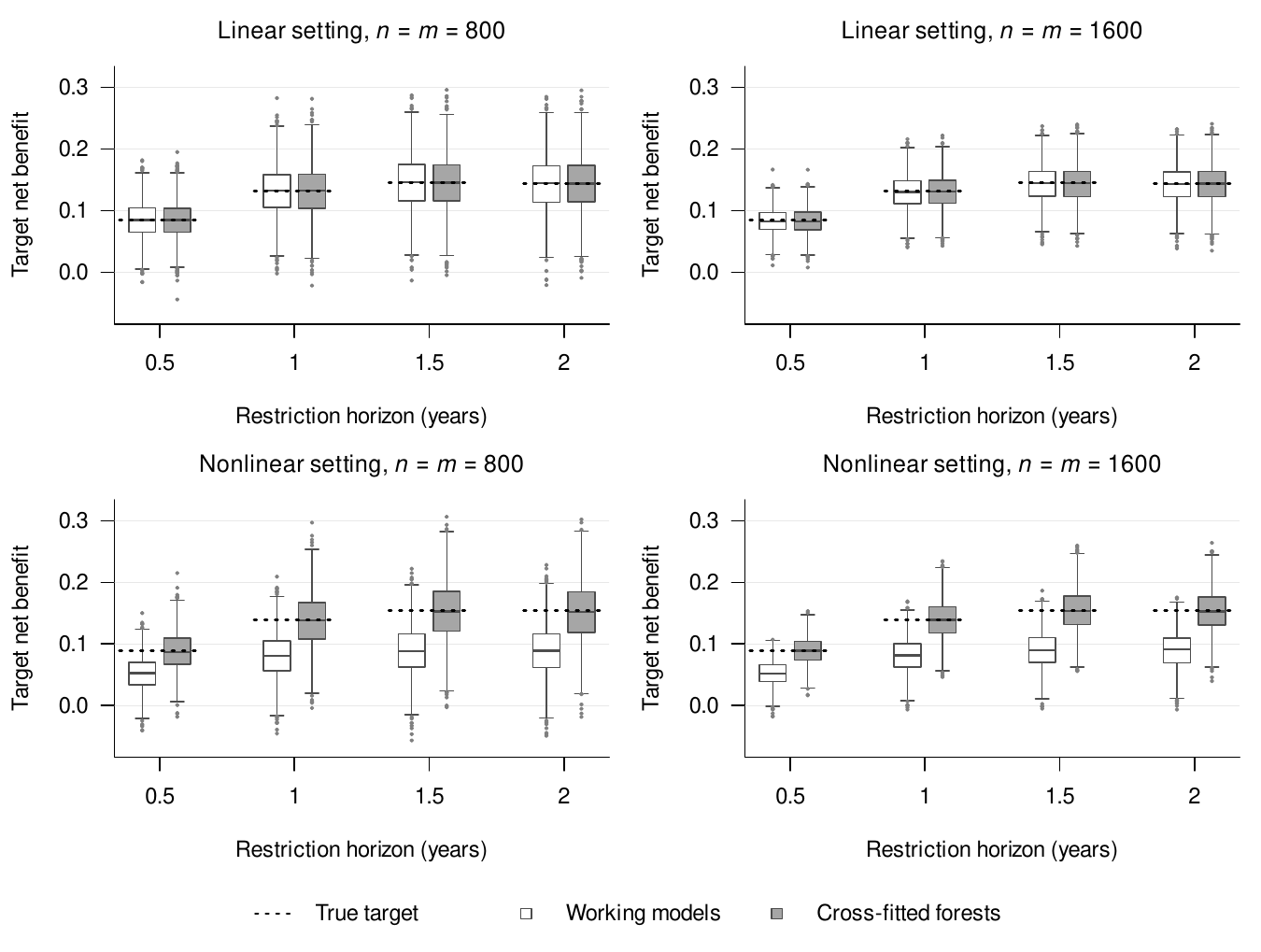}
\caption{Distributions of augmented net-benefit estimates across follow-up horizons in the linear and nonlinear settings.}
\label{fig:sim-hierarchical}
\end{figure}

Figure~\ref{fig:sim-hierarchical} shows that both approaches are centred
near the true effects when the working models are correct, with slightly
greater variability for forests. Under nonlinear covariate effects, the
working models underestimate target benefit, whereas forests largely
remove this bias at the cost of greater variability. Increasing the sample
size reduces variability for both approaches but does not remove the
working-model bias. Thus flexible fitting also helps to accommodate
complex covariate effects relevant to a hierarchy of outcomes.
The target
net benefit need not increase monotonically with follow-up: as deaths
and events occur, some pairs are decided by a higher-priority outcome
rather than by their biomarker difference.

\section{Geographic transport of treatment benefit in a stroke trial}\label{sec:application}
\subsection{Trial and study populations}

The third International Stroke Trial, IST-3, investigated whether intravenous
alteplase given within six hours of acute ischaemic stroke improved survival
with independence, particularly in older patients underrepresented in
earlier trials. The trial enrolled 3035 patients at 156 hospitals
in 12 countries during 2000--2011 \citep{IST32012}. Eligible patients had brain imaging
excluding haemorrhage and no clear indication or contraindication for
thrombolysis. Participants were assigned to alteplase, 0.9 mg/kg up to
90 mg, or control, with usual stroke care in both groups. The primary endpoint was being alive and
independent at six months, defined by an Oxford Handicap Score of
0--2. This outcome occurred in 37\% and 35\% of the alteplase and control
groups, respectively, with an adjusted odds ratio of 1.13 and a
95\% confidence interval of 0.95--1.35 \citep{IST32012}.
A secondary ordinal analysis favoured alteplase despite an early increase
in mortality.

We use the publicly available data of \citet{IST3data} to transport the
alteplase--control comparison from non-UK participants to UK participants.
UK outcomes are withheld from model fitting and used only as a benchmark.
Excluding records with imputed six-month outcomes, retrospectively
predicted National Institutes of Health Stroke Scale scores,
or unknown death time leaves 1451 non-UK source participants and
1246 UK target participants with complete covariates and comparison
outcomes. UK participants were older, with mean age 78.5 versus 76.8 years,
had higher mean stroke scale scores, 13.2 versus 11.2, and more often had total
anterior circulation stroke, 50.4\% versus 33.8\%. The supplementary material gives the cohort flow and baseline characteristics.

\subsection{Hierarchical comparison and estimation}

Our comparison prioritizes survival through day 183, followed by
six-month disability. A survivor wins over a participant who dies; if
both die, the later death wins. If both survive, the lower handicap score wins,
with scores ranging from 0, no symptoms, to 5, severe disability.
Equal recorded death days or equal survivor handicap scores produce a tie.
By day 183, 23.5\% of alteplase and 23.0\% of control
participants had died in the non-UK cohort, compared with
31.5\% and 32.7\%, respectively, in the UK cohort.
This hierarchical endpoint differs from the trial's primary endpoint.
For an independent
alteplase--control pair, we estimate net benefit,
$p_W-p_L$, and the win ratio, $p_W/p_L$, where $p_W$ and $p_L$ are the
win and loss probabilities under this rule. Positive net benefit and
a win ratio above one favour alteplase.

We apply the augmented estimators in Sections~\ref{sec:estimation}
and~\ref{sec:crossfit} using age, sex, stroke scale score, systolic blood pressure,
onset-to-randomization delay, atrial fibrillation, recent antiplatelet
use, total anterior circulation stroke, visible infarction on baseline
imaging, and Glasgow Coma Scale. Direct non-UK comparisons show
the effect before transport.

The working-model analysis estimates $r$ from pooled logistic population
membership regression. Within each source arm, a Cox model for survival and a multinomial logistic model for handicap score among day-183 survivors use all ten covariates, entering continuous covariates linearly. The fitted survival and disability
distributions give the conditional pairwise means $\mu$ for the win
and loss kernels. The flexible analysis replaces these regressions with
probability forests for membership and survivor handicap score, and random survival
forests for survival. It uses five-fold cross-fitting, with tuning
confined to the training subjects and 5000 trees in each final forest.
Working-model and direct confidence intervals use standard errors from
2000 participant bootstrap samples; forest intervals use empirical
influence projections. Bootstrap avoids model-specific analytic variance calculations.
Win-ratio intervals are formed on the log scale.
The supplementary material gives the fitting details.

\subsection{Results}

\begin{figure}[tbp]
\centering
\includegraphics[width=\textwidth]{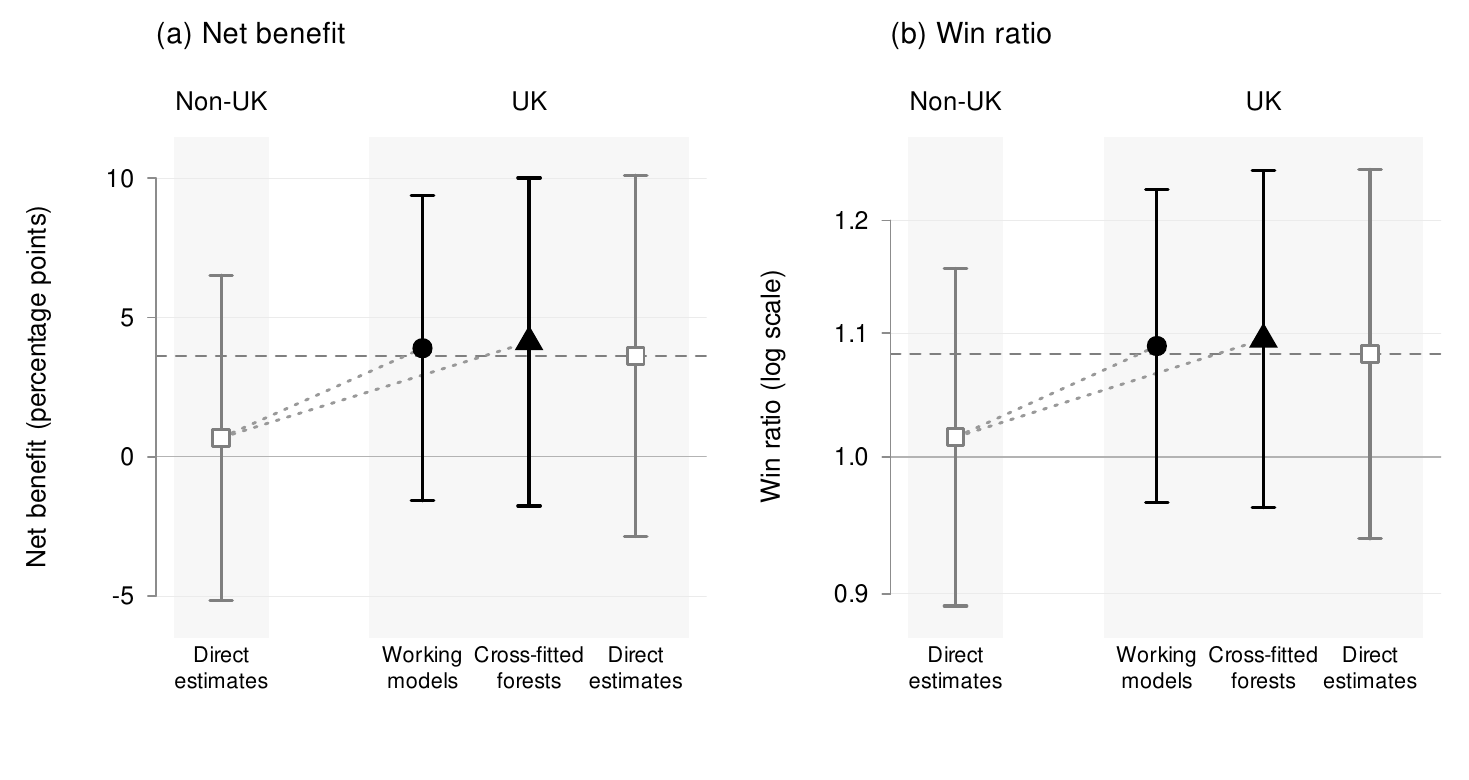}
\caption{Direct and transported estimates of (a) the net benefit and (b) the win ratio in IST-3, with 95\% confidence intervals.}
\label{fig:application-transport}
\end{figure}

Table~\ref{tab:application} compares the direct and transported estimates.
The direct non-UK net benefit is 0.68 percentage points, compared with
3.62 points in the UK. The transported working-model and forest estimates
are 3.90 and 4.12 points, respectively. Their win ratios are 1.089 and
1.095, compared with 1.015 in non-UK participants and 1.082 in UK
participants. Adjusting for the UK covariate distribution thus brings
both net benefit and the win ratio substantially closer to the direct UK
benchmark, with similar results from the two nuisance-fitting approaches, as
shown in Figure~\ref{fig:application-transport}.
The transported working-model net benefit differs from the direct UK estimate by 0.28 percentage points, with 95\% confidence interval $-8.21$ to $8.76$ accounting for the shared UK covariates, as detailed in the supplementary material. The UK benchmark is therefore compatible with the transported estimate, but this interval is too wide to confirm transportability.

The greater estimated benefit in the UK may partly reflect its higher
prevalence of total anterior circulation stroke. 
Both nuisance approaches
predicted greater alteplase benefit within this group than within other
stroke types. Holding the source outcome predictions fixed, reweighting
non-UK participants to the UK proportion with total anterior circulation
stroke increased the overall predicted treatment benefit.
The supplementary material gives the subgroup comparisons and
reweighting calculation, along with additional covariate and
survival-model analyses.

\begin{table}[tbp]
\setlength{\belowcaptionskip}{6pt}
\caption{Direct and transported IST-3 treatment comparisons under the survival--disability hierarchy}
\label{tab:application}
\begin{tabular*}{\textwidth}{@{\extracolsep{\fill}}lrcrc@{}}
\toprule
Analysis & Net benefit & 95\% CI & Win ratio & 95\% CI\\
\midrule
\multicolumn{5}{l}{Non-UK population}\\
\quad Direct estimates & $0.68$ & ($-5.15$, $6.52$) & $1.015$ & ($0.892$, $1.156$) \\
\addlinespace[5pt]
\multicolumn{5}{l}{UK population}\\
\quad Transported: working models & $3.90$ & ($-1.58$, $9.37$) & $1.089$ & ($0.966$, $1.228$) \\
\quad Transported: cross-fitted forests & $4.12$ & ($-1.77$, $10.01$) & $1.095$ & ($0.962$, $1.247$) \\
\quad Direct estimates & $3.62$ & ($-2.87$, $10.11$) & $1.082$ & ($0.939$, $1.248$)\\
\bottomrule
\end{tabular*}
\begin{tabnote}
CI, confidence interval; UK, United Kingdom. Net benefit is in percentage points.
\end{tabnote}
\end{table}

\section{Discussion}\label{sec:discussion}

 The growing use of generalized pairwise comparisons, including net benefit, win ratio, win odds, and the desirability of outcome ranking, in clinical trials makes generalization of these effects an important practical problem. Unlike the transported average treatment effect, a general pairwise effect depends on both outcome distributions beyond their means, and the target covariate law enters twice. Projections of the $U$-statistics account for these two contributions and the dependence induced by shared subjects, while an exact bias identity establishes robustness directly through the density ratio and conditional pairwise mean. The supplementary sensitivity analyses illustrate how departures from transportability affect the resulting comparisons and motivate more systematic assessment of this assumption.

Both theoretical and empirical results support augmented estimation over weighting or standardization alone in terms of efficiency and robustness. In practice, the choice of nuisance estimators balances computational cost against flexibility and potential gains in robustness and precision. Working models are computationally economical and allow direct modelling of the conditional pairwise mean, for example through probabilistic index regression, without specifying the full outcome distribution. Forests and boosting accommodate nonlinear relationships and interactions. Although repeated fitting and prediction over covariate pairs increase computation, the reported computing times indicate that these methods remain computationally practical in the settings studied. The super learner \citep{vanDerLaan2007} offers a natural extension by combining candidate learners through cross-validation to better adapt to the underlying nuisance functions, albeit at additional computational cost.

Most IST-3 participants in Section~\ref{sec:application} had complete follow-up over six months, allowing us to focus on fully observed comparison outcomes. In other trials, however, \emph{censoring} before the target horizon may leave pairwise comparisons unresolved. In the single-study setting, inverse-probability-of-censoring weighting recovers win probabilities by weighting observable comparisons to account for censoring \citep{Dong2020Censoring}. This approach also accommodates composite endpoints with prespecified equivalence margins for defining ties \citep{Cui2025IPCW}. Multiple imputation uses observed histories to impute missing outcomes, allowing comparisons to incorporate both observed and imputed information \citep{Wang2023Imputation,Wang2025Restricted}. These approaches illustrate how partially observed outcomes can inform comparisons beyond what baseline covariates alone provide; for example, a one-year outcome history can help predict a comparison defined at two years. Because this use of partial information involves outcome modelling, it would be desirable to retain the resulting efficiency gains while providing robustness to outcome-model misspecification. Extending these ideas to transportability requires deriving the efficient influence function under censoring and assessing double robustness with respect to the outcome and censoring models, together with the robustness properties of the transport models. These questions require substantial methodological development beyond the current framework.

Sensitivity analysis for violations of conditional pairwise transportability is a further substantive extension. A central challenge is that the assumption cannot be tested from source outcomes and target covariates alone. One approach would specify a sensitivity function for differences between source and target conditional pairwise means and average it over target covariate pairs. Plausible restrictions, informed by clinical judgement or external information, could yield bounds or tipping points for net benefit and related contrasts. For the win ratio and win odds, sensitivity parameters should respect the trinomial constraints on win, loss, and tie probabilities. Measured prognostic differences could help calibrate these parameters and assess the sensitivity of transported conclusions.

\section*{Acknowledgement}
The analysis uses IST-3 data provided by Peter Sandercock on behalf of the IST-3 Collaborative Group. The author gratefully acknowledges the IST-3 Collaborative Group, the trial joint sponsors, The University of Edinburgh and the Lothian Health Board, and the chief funding agencies: UK Medical Research Council, Health Foundation UK, Stroke Association UK, Research Council of Norway, AFA Insurances Sweden, Swedish Heart Lung Fund, The Foundation of Marianne and Marcus Wallenberg, Polish Ministry of Science and Education, Australian Heart Foundation, Australian National Health and Medical Research Council, Swiss National Research Foundation, Swiss Heart Foundation, Assessorato alla Sanita, Regione dell'Umbria, Italy, and Danube University. This work was supported by the National Heart, Lung, and Blood Institute of the National Institutes of Health under award R01 HL149875.

\section*{Supplementary material}
The supplementary material includes proofs of all theoretical results, technical details, additional simulations, sensitivity analyses and further details of the data analysis. It also includes the R package \texttt{pairtransport} and documented code that reproduce all tables and figures. These materials are available from the author. Individual participant data for the first and third International Stroke Trials are publicly available from the University of Edinburgh DataShare repository \citep{IST1data,IST3data}.

\bibliographystyle{abbrvnat}
\bibliography{references}

\end{document}